\documentclass[sigconf,nonacm]{acmart}
\usepackage{iftex}
\ifXeTeX\else
  \PackageError{octopus}{This manuscript must be compiled with XeLaTeX}{}
\fi
\usepackage{booktabs}
\usepackage{tabularx}
\usepackage{array}
\IfFileExists{xurl.sty}{\usepackage{xurl}}{}
\setcopyright{none}
\title[How Does It Know Me?]{How Does It Know Me?\texorpdfstring{\\}{ }
Interpreting and Negotiating Longitudinal Personalization}
\author{Zhigang Ni}
\affiliation{
  \department{Advertising and Branding Institute}
  \institution{Communication University of China}
  \city{Beijing}
  \country{China}}
\email{gangni925@gmail.com}

\author{Season Ji}
\affiliation{
  \institution{Tsinghua University}
  \city{Beijing}
  \country{China}}
\email{jij23@mails.tsinghua.edu.cn}

\author{Weinan Shi}
\affiliation{
  \department{Department of Computer Science and Technology}
  \institution{Tsinghua University}
  \city{Beijing}
  \country{China}}
\affiliation{
  \department{Key Laboratory of Pervasive Computing}
  \institution{Ministry of Education}
  \city{Beijing}
  \country{China}}
\email{swn@tsinghua.edu.cn}

\author{Chun Yu}
\affiliation{
  \department{Department of Computer Science and Technology}
  \institution{Tsinghua University}
  \city{Beijing}
  \country{China}}
\affiliation{
  \department{Key Laboratory of Pervasive Computing}
  \institution{Ministry of Education}
  \city{Beijing}
  \country{China}}
\email{chunyu@tsinghua.edu.cn}

\hypersetup{pdfauthor={Zhigang Ni, Season Ji, Weinan Shi, Chun Yu},pdfsubject={Preprint}}

\begin{abstract}
Longitudinal assistants accumulate context and representations of their users, yet people may struggle to understand why an expected result does not appear or how to reshape an interpretation. We examine these experiences through a twelve-day deployment of Octopus, which uses everyday recordings and goals elicited through profile-building dialogue to generate short personalized suggestion cards. Twelve exit interviews and targeted record checks show three difficulties. Participants struggled to explain absent results and decide what to try next. They recognized concerns in representations while contesting scope, emphasis, or rationale. In one retained case, accepting a card changed a profile priority without specifying what was endorsed. Participants also found value in recording review and dialogue before a card appeared. We argue that longitudinal personalization becomes an interaction object in its own right: people negotiate how the system interprets them and how it interprets their responses.
\end{abstract}

\ccsdesc[500]{Human-centered computing~Empirical studies in HCI}
\ccsdesc[300]{Human-centered computing~Human computer interaction (HCI)}
\ccsdesc[300]{Computing methodologies~Intelligent agents}
\keywords{longitudinal personalization, user modeling, listening assistants, personal informatics, reflection, human--AI interaction}

\begin{document}
\maketitle

\section{Introduction}

Longitudinal personalization is an evolving relationship between what a system retains, how it interprets a person, what it surfaces, and how the person responds. Recent assistants combine stated intentions with ongoing context, or conversational memories with plans and sensor data, to support activities over time \cite{choi2026ina,bloom2026}. Field studies of proactive assistance also show how receptivity depends on timing and contextual relevance \cite{kuo2026proactive}. As these systems retain more personal context, the interpretation accumulated along the way becomes consequential even before it produces a recommendation.

This evolving relationship poses an interaction problem: people may lack visibility into where personalization currently is, what a representation means, or what a response will change. A quiet screen offers few clues about whether context is usable. A visible goal says little about why it has a particular priority. An acceptance button may affect a representation without making that consequence understandable. Receiving a useful recommendation is one part of this experience, but it is not the whole of it.

We study this problem through Octopus, a longitudinal listening assistant. Participants used a phone recorder and a desktop environment to review contextual material and discuss goals and concerns in profile-building dialogue. The assistant used available context and the retained profile to generate cards: short personalized observations or suggestions, sometimes with a next step. The assistant maintained a model-derived representation of goals, values, preferences, and relations expressing why something might matter. During exit interviews, participants also appraised fuller representations prepared from their exported data. Octopus provides an empirical setting in which people had to make sense of both an intermittently responsive assistant and an evolving account of themselves.

P03 remembered doing what the assistant seemed to need: recording a substantial part of a day, with speech that sounded clear. Yet there was no card to read. ``I thought I had recorded very clearly that day, and for long enough,'' the participant recalled, ``so I was very puzzled: why was there no card for that day?'' P03 knew what they had done. What the assistant had made of that activity was much harder to see.

We ask:
\begin{quote}
How do people interpret and negotiate a longitudinal assistant's personalization process when its intermediate states, model-derived representations, and feedback consequences are only partially legible?
\end{quote}

Our analysis centers participant accounts from twelve exit interviews, supported by individual questionnaire responses and targeted checks of deployment records and interview artifacts. The central contribution is an account of negotiating a model-derived representation of oneself. We develop that account alongside the conditions under which participants encountered the representation and the consequences of responding to it:
\begin{itemize}
  \item We show how an absent expected result invited different explanations and repair actions, extending accounts of algorithmic opacity to uncertainty about progress through personalization.
  \item We describe how participants qualified recognizable representations, contested reasons and priorities, and sought control over their revision, persistence, and authorship.
  \item We show how personalization continues through interaction: in one retained case, an ambiguous acceptance had a concrete and persistent profile consequence, while participants found value in reviewing recordings and dialogue before a personalized result appeared.
\end{itemize}

\section{Related Work}

\subsection{Longitudinal Assistance, Personal Informatics, and Reflection}

Recent assistants combine several kinds of personal context across repeated interactions. INA uses a stated intention and screen context to judge task alignment and offer interventions \cite{choi2026ina}. Bloom combines wearable activity, plans, and qualitative conversational context in LLM-supported coaching over a four-week deployment \cite{bloom2026}. Their purposes remain comparatively explicit: intentional digital activity and physical-activity behavior change. Broader inference from everyday traces is also established. GUM constructs and revises user propositions from computer activity \cite{Shaikh2025GUM}, while Before You Say It examines person-specific behavioral inference from longitudinal conversations \cite{Samaradivakara2026Before}. Octopus's use of accumulated context is therefore a setting for the interaction problem we study, rather than a technical novelty claim.

Personal informatics provides a longer-standing account of what people do with such material. Li et al. distinguish preparation, collection, integration, reflection, and action, identifying barriers throughout that process \cite{Li2010PersonalInformatics}. Lived-informatics research situates tracking within everyday goals and social practices \cite{Rooksby2014Lived}; Epstein et al. further account for decisions about tools, lapsing, and resuming \cite{Epstein2015LivedModel}. These perspectives make collection and review part of the experience to be understood. They also resist treating retained data as a neutral or continuously available record of life.

Revisiting records can provide a basis for reflection without equating review or description with deeper reflection \cite{FleckFitzpatrick2010Reflection}. Bentvelzen et al. identify temporal perspective, conversation, comparison, and discovery as design resources for supporting reflection \cite{Bentvelzen2022ReflectionResources}. These resources help position review and dialogue without assuming their effectiveness.

Audio-based assistance offers another way to revisit experience. Memoro uses wearable audio context and LLMs to provide concise memory assistance in real-time conversation \cite{Zulfikar2024Memoro}. Its evaluation concerns memory augmentation, rather than a longitudinal user model. In Octopus, reviewing recordings, describing oneself in dialogue, and encountering a card offered different occasions for recollection or deliberation. We examine those occasions when the system also accumulates an interpretation of the person. The personal-informatics stages are a conceptual precedent, not a one-to-one mapping onto Octopus's technical components.

\subsection{Scrutable, Inspectable, and Negotiable User Models}

People's ability to inspect and control a user model is a long-standing concern in personalization. Kay and Kummerfeld frame scrutability around access to models that may otherwise be invisible, erroneous, or distributed across a person's digital environment \cite{KayKummerfeld2012Scrutable}. Natural-language presentation and dynamic adjustment are also established: Balog et al. expose a recommendation model in a form users can understand, validate, and change \cite{Balog2019Scrutable}. Octopus builds on this lineage; inspectable, controllable, or naturally expressed user models are not its novelty.

The form of correction matters. Explanation-based correction connects explanations of model predictions to corrective input from users; Kulesza et al. demonstrate this connection in an interactive text classifier \cite{kulesza2015correction}. Human--AI interaction guidelines likewise address understandable behavior, efficient correction, and control \cite{amershi2019guidelines}. These precedents establish correction as part of interaction with a model, rather than an activity reserved for its developers.

Our contribution concerns what participants wanted to negotiate when that model described them across situations and time. Someone could recognize a goal while disputing its attributed motive, agree that a topic mattered while contesting its emphasis, or want an earlier profile preserved without continuing to guide current suggestions. We use \emph{negotiation} for inspection, contestation, contextualization, reformulation, and revision requests, including requests for history and a parallel personal interpretation. These are dimensions developed from the Octopus accounts. The term does not presume that every request was incorporated, or that agreement would certify the representation as objectively true.

\subsection{Evaluating Personalization as a Process}

User-centric recommender evaluation separates objective system properties and behavior from perceived quality and experience. Knijnenburg et al. show why predictive accuracy alone gives an incomplete account of user experience \cite{Knijnenburg2012UX}. The distinction also matters for proactive assistance. Kuo et al. analyze viewing, dismissing, and not responding separately from subjective perceptions, attending to workflow timing and contextual relevance \cite{kuo2026proactive}. A recorded action and a participant's appraisal answer different questions about an encounter.

Feedback complicates the relationship further. Jawaheer et al.'s review distinguishes explicit and implicit feedback by properties including cognitive effort, scale, domain relevance, and noise \cite{Jawaheer2014Feedback}. Behavior is consequently not a self-explanatory statement of preference. In Octopus, a response could concern content, timing, the representation, or the effort of obtaining any result. The assistant could nevertheless use that response to change retained state.

This introduces a second interpretation alongside the user model: how the system interprets the person's response to it. The present study examines both. Keeping feedback attached to an artifact, version, and requested change can make an update inspectable, but does not guarantee one recoverable meaning for a click. We ask what a response is about and what the assistant is entitled to learn from it, while attending to value in review and dialogue as well as final recommendations.

\section{Octopus as Participants Experienced It}

\subsection{Recording, Talking, and Looking for Cards}

\begin{figure*}[t]
  \centering
  \includegraphics[width=\linewidth]{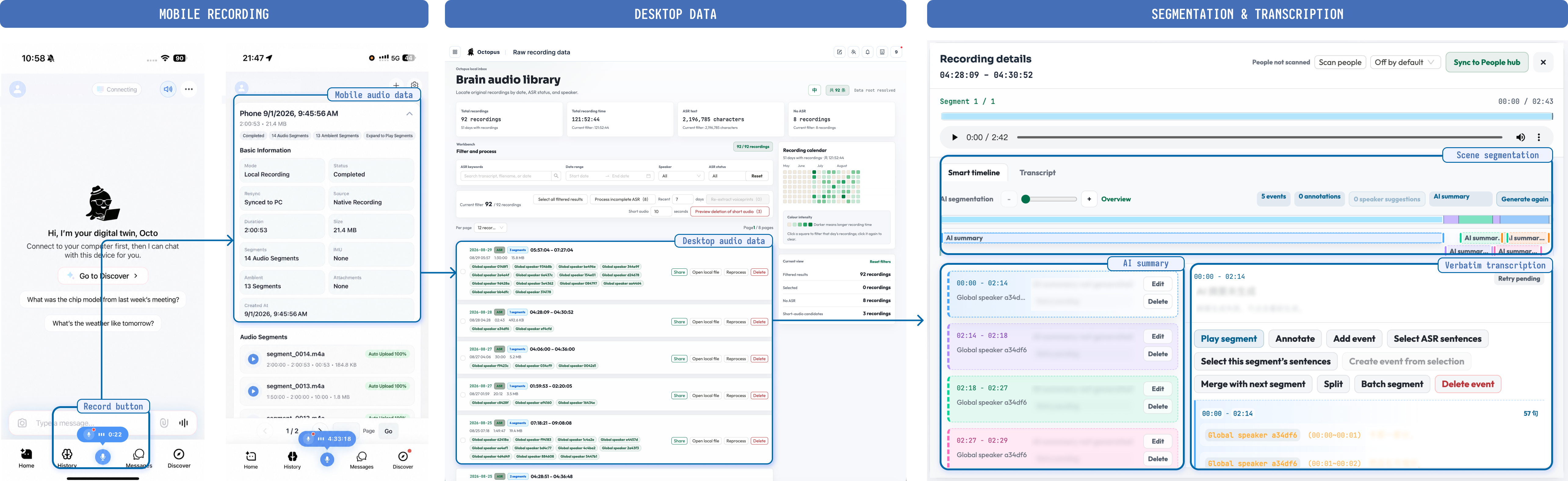}
  \caption{Interfaces participants used to record and review material. (a) Mobile recording supported all-day capture that could be paused. (b) The desktop recording-data view organized recordings by date and segment for playback. (c) The scene-segmentation and transcription view. The screenshots use researcher-owned demonstration data with identifying information masked, not participant data.}
  \label{fig:ui-rec}
  \Description{Three interface panels show mobile recording controls, a desktop library organized by recording and segment, and a scene-segmentation and transcription view. Identifying information is masked.}
\end{figure*}

Octopus combined a phone recording application with a desktop assistant environment. The phone supported all-day recording while being carried, whereas the desktop handled transcription, analysis, and interaction with the agent after synchronization. This arrangement used the desktop's greater local computing capacity while keeping recordings and transcripts on participants' own devices (Figure~\ref{fig:ui-rec}). The desktop recording-data view organized material by date and segment. Participants could open recordings, replay audio, and inspect timeline or transcription views (Figure~\ref{fig:ui-rec}b--c). This view was both an entry point for revisiting the day's activity and a way to judge whether a recording had entered the system.

\begin{figure*}[!tp]
  \centering
  \includegraphics[width=\linewidth,height=0.89\textheight,keepaspectratio]{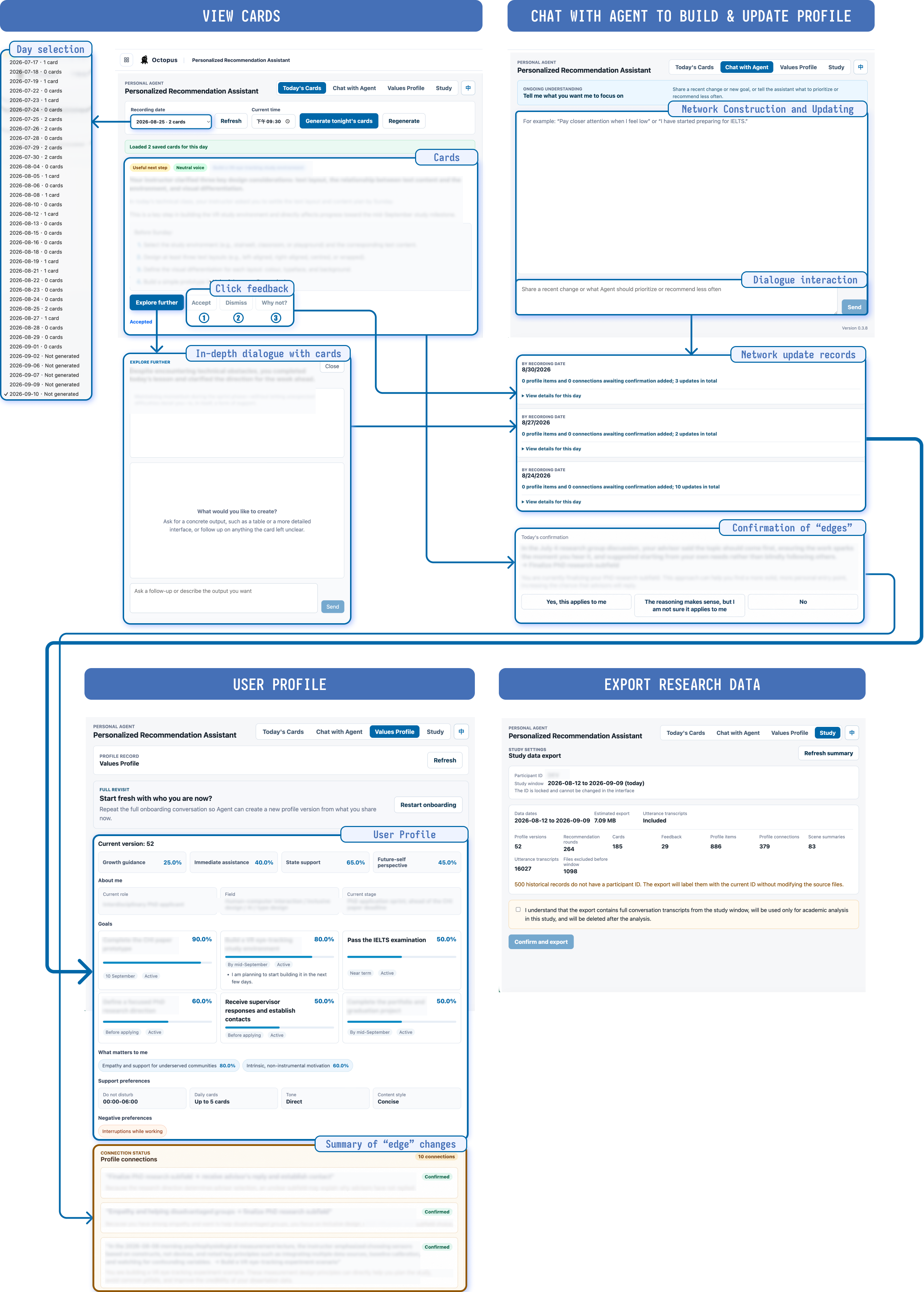}
  \caption{Interfaces participants used to build profiles and view cards. (a) Dialogue with the agent established a profile during the first conversation and added information in later conversations. (b) The profile page displayed goals, priorities, and status. (c) After selecting a date, participants could request that day's cards, accept or dismiss a card, or explain why it should not have been recommended; when no card was available, a pending relation could appear for confirmation. The screenshots use researcher-owned demonstration data with identifying information masked, not participant data. They illustrate the interfaces and do not establish that any operation successfully updated a profile.}
  \label{fig:ui-card}
  \Description{A montage shows card selection and feedback, dialogue with the agent, profile and relation views, and relation-confirmation controls. Identifying information is masked. Arrows illustrate interface relationships, not verified participant-level updates.}
\end{figure*}

In onboarding, the agent invited a participant to discuss a concrete recent concern and used follow-up dialogue to form an initial profile. Participants could subsequently add context through agent dialogue. The profile view showed information about their current situation and goals, including priority percentages, time horizons, and status (Figure~\ref{fig:ui-card}a--b).

Cards were requested by selecting a date and clicking \emph{View Cards} (Figure~\ref{fig:ui-card}c). Generation was user-triggered rather than an automatic nightly delivery. The intended routine was to review the day's cards in the evening, and an empty result was permitted. A card brought together a moment from contextual material, an observation, why it might matter to a goal or value, and an optional next step. The interface offered acceptance, dismissal, and an opportunity to explain why an item should not have been suggested. On an empty-card day, a pending relation could instead appear for confirmation. These confirmation items and final cards were separate interaction objects, despite their potential to look alike to participants.

The profile view included a \emph{Get to Know Me Again} control that restarted onboarding. Field documentation describes earlier profile versions and recordings as retained when this control was used. This distinction between restarting an active profile and deleting accumulated material became consequential when participants worried about losing their history. Direct editing and the accessibility of earlier versions were also topics of interview discussion.

\subsection{A Representation with Multiple Presentations}

The assistant's structured representation, called a \emph{causal-interest network}, included goals, values, concerns, people, preferences, and relations. Here, ``causal'' refers to an encoded account of why something matters, such as a connection between valuing family and planning a trip. A goal could have a priority and temporal status; a relation could retain a claim, endpoints, confidence, source, confirmation status, and evidence. These fields recorded the assistant's interpretation, including distinctions between stated and inferred material. Figure~\ref{fig:ui-card}b--c shows the profile, relation-confirmation, and card-feedback interfaces through which this model-derived representation could become visible and open to response.

The deployment interface exposed a partial view of this representation. Goals and priorities appeared in the profile, while pending relations were presented individually. Participants did not browse the complete underlying graph in that view. Exit interviews offered a fuller occasion for appraisal: the researcher prepared profile and relation statements from participants' final exports, using field mappings and source keys to connect the rendered statements to retained data. Thus, an appraisal during use and an appraisal during an interview could concern different presentations of related content.

The network matters here as a model-derived account of the person, rather than as graph structure alone. A confirmation records a response to a statement. Understanding whether the person endorsed its scope, motive, wording, or continued relevance requires attention to the surrounding interaction.

\subsection{System Structure and Multiple Paths through Personalization}

\begin{figure*}[t]
  \centering
  \includegraphics[width=\linewidth]{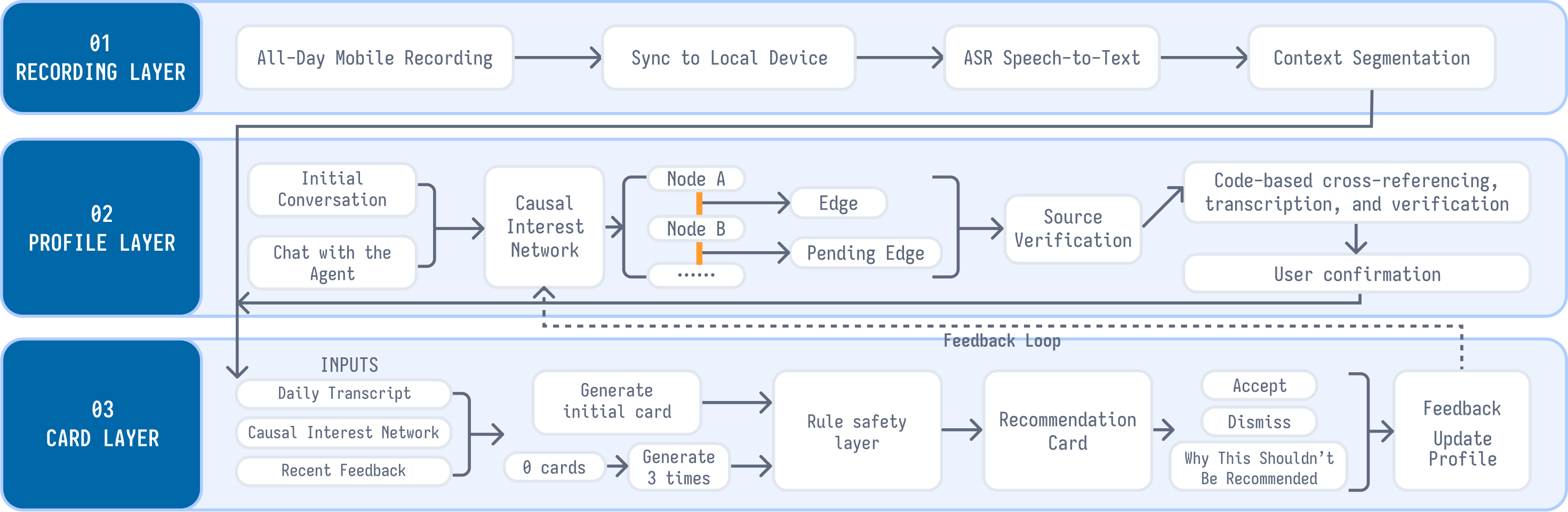}
  \caption{Octopus's three-layer structure. In the recording layer, all-day mobile recordings were synchronized locally for speech-to-text processing and context segmentation. In the profile layer, initial and subsequent dialogue constructed a causal-interest network: nodes represented goals, values, concerns, people, and preferences, while edges recorded claims about why they mattered together with confidence, source, and confirmation status. Source checks and user confirmation could change edge status. In the card layer, the day's transcript, the network, and recent feedback supplied candidate cards, which passed through the lightweight rule safety layer before presentation. Acceptance, dismissal, and explanations of why an item should not have been recommended could feed back into the profile. The schematic summarizes system structure; it does not imply that every participant traversed every stage, saw every output, or that each feedback action produced a successful semantic update.}
  \label{fig:arch}
  \Description{A three-layer schematic connects mobile recording, local synchronization, speech-to-text processing, and context segmentation; dialogue, a causal-interest network, source verification, and user confirmation; and card generation, safety rules, recommendation presentation, and feedback.}
\end{figure*}

Figure~\ref{fig:arch} summarizes the system's three-layer structure. The recording layer produced transcripts and segmented contextual material. The profile layer maintained the causal-interest network, a structured representation of what mattered to a person and why. The card layer combined the day's material, the network, and recent feedback to produce candidate cards, and returned feedback to the profile.

Octopus's interaction structure is not a single recording-to-profile-to-card pipeline. Onboarding and subsequent dialogue contribute directly to the representation. Recordings supply ASR and contextual material along a separate path. Generation combines a representation with available contextual material and recent feedback. Confirmation and card feedback can, in turn, be associated with retained representation updates. Figure~\ref{fig:arch} marks these paths; the interfaces participants encountered appear in Figures~\ref{fig:ui-rec} and~\ref{fig:ui-card}.

Octopus supported both local and API-based configurations for ASR and LLM components. Under the default configuration, ASR ran locally and downstream LLM calls used DeepSeek V4 Flash.

Generation records preserve attempts, final cards, empty-output labels, and references to context and profile versions. Profile histories also retain some confirmation and feedback updates. We use those records to check particular encounters in the findings, especially where an empty output or an acceptance action would otherwise invite a stronger interpretation than the evidence supports.

\section{Method}

\subsection{Deployment and Participants}

The 12-day deployment took place in late August 2026. Day 1 was primarily used for installation and setup, and the formal recording routine generally began on Day 2, although some participants began recording on Day 1. Participants used their own phones and computers and were asked to obtain at least six hours of substantive recording per day. They could pause recording and were asked to check the desktop assistant in the evening. The researcher provided installation and use support throughout. The completion sequence was data export, an exit questionnaire, and a semi-structured interview.

Participants were recruited through open calls in online communities. Eligibility required being at least 18 years old, owning a smartphone that could be carried throughout the day and a computer suitable for installing the desktop application, and being able to meet the daily recording target and check the system each evening. Respondents routinely in settings where recording was not possible needed to be able to meet the target after pausing during those periods. The screening questionnaire received 241 responses. Eligible responses were scored and ranked on information density, recording habits, protocol adherence, recording environment, and device suitability; the 18 highest-scoring respondents were enrolled. Screening did not select participants by anticipated recording content or conversation topics.

Of the 18 enrolled participants, 13 reached the completion stage. Twelve completed the exit questionnaire and interview and form the analytic sample; P10 completed the data export but not the interview. Participants are reported under anonymized study identifiers P01--P13, with P10 excluded from the interview sample. The identifiers are used only for reporting and do not indicate order or analytic groups.

The screening-based demographic summary describes the 18 enrolled participants, not the twelve-person interview subset. Nine were aged 18--22, five 23--25, three 26--30, and one 31--40. Eleven primarily studied or worked in person with others, four primarily remotely with frequent voice communication, and three split their time roughly evenly between online and in-person settings. Seven reported a relatively consistent prior recording practice, six recorded occasionally, and five had tried but not sustained recording. Eight expected their daily recordings to contain more than four hours of valuable information, nine two to four hours, and one expected one to two hours.

Participants received CNY 50 after successful software installation. Additional compensation varied with recording duration/completion, overall task participation, profile construction, and non-empty card-generation outcomes. Non-empty card output was treated as completion of the full pipeline and corresponded to the highest compensation tier. Participants who did not complete an interview did not receive the remaining study-participation compensation. Participants could skip interview questions or stop the interview.

The study received institutional review board approval at the authors' institution. Participants provided written informed consent before installation. Under the ordinary deployment protocol, original audio remained on participants' own devices and was not accessed by researchers. The consent form stated that Research-tab exports excluded original audio, would be used only for this study, and would be deleted after analysis. When other people were present, participants were instructed to notify them that recording was occurring and ask whether they agreed. Participants were also instructed to avoid sensitive or confidential settings and content. Participants could pause or delete recordings, request deletion of data segments, or withdraw. Exit interviews were audio-recorded for transcription and reported anonymously.

Eleven of the twelve interview participants have matching deployment exports. P12 completed phone recording but not the desktop component and has no deployment export; we use P12's interview only as an account of experience.

\subsection{Interviews and Supporting Materials}

All twelve analytic participants completed exit interviews conducted by the same researcher by video call in a quiet setting within approximately one week after the deployment ended. Sessions were recorded and lasted approximately 26--72 minutes. Interview prompts first invited accounts of overall experience and memorable days, then explored recording, processing, looking for cards, and feedback. Participants discussed occasions they chose not to record, their explanations for empty results, and what they expected the assistant to know. The interviews also asked about moments of reflection or value beyond cards and about desired changes to the system.

The interviewer prepared export-derived materials for discussing selected days, profile statements, and relations. These included profile checklists, mappings to underlying fields, and source keys; the preparation procedure also specified claim-only relation lists with shuffled order. Participants were asked whether descriptions matched what they had said and how they saw themselves, and whether proposed relations captured their reasons. Card review was conditional on relevant experience. Some interviews included screen sharing and operational guidance. We retained the distinction between a participant's initial account and an answer following an explanation or proposed interpretation.

All twelve interview participants completed the exit questionnaire, with identifiers corresponding one-to-one. It was administered once at the end of the study and covered recording and desktop use, card encounters, dialogue and feedback, problems, system understanding, burden, privacy, willingness to continue, memorable moments, and desired changes. We use individual responses alongside the interviews.

The questionnaire included only the Insight and Exploration subscales of the Technology-Supported Reflection Inventory (TSRI) \cite{Bentvelzen2021TSRI}, each comprising three items rated from 1 (strongly disagree) to 7 (strongly agree). All six items were positively scored, with no reverse coding or missing responses among the twelve participants. A participant's subscale score is the arithmetic mean of its three items. Insight scores had a sample mean of 5.19 (sample SD=0.75), and Exploration 5.69 (sample SD=0.54). Figure~\ref{fig:tsri} shows participant-level scores and descriptive sample summaries. These post-only data do not establish change, effectiveness, or population-level effects. The interview-preparation files supported checks of what a rendered statement selected or changed, particularly in P11's case.

\subsection{Qualitative Analysis}
\label{sec:qualitative-analysis}

Interview recordings were automatically transcribed and manually checked. Coding was inductive and interpretive, informed by reflexive thematic analysis \cite{braun2006using, braun2019reflecting}; one researcher coded the transcripts, and consistent with this approach we do not report an intercoder-reliability coefficient. As a comparison, an LLM-based agent (OpenAI Codex CLI running GPT-5.6 Sol) applied a fixed prompt to produce a separate set of candidate codes from the same de-identified transcripts. The researcher compared the two coding outputs and returned to the transcripts to accept, revise, or discard candidate codes and refine the developing themes; where they diverged, the transcript governed. This follows recent HCI workflows in which a model proposes candidate codes and a researcher adjudicates them \cite{gao2024collabcoder, xiao2023supporting}. The comparison served to flag passages that might otherwise have been missed, not as an independent second coder \cite{schroeder2025llmqual}. The same agent used constrained, task-specific prompts to locate candidate entries in de-identified deployment records; every retained entry was checked against its source file by the researcher. The agent did not draft the manuscript or generate quotations, and the researcher made all final analytic judgments. English quotations are translations of the Chinese transcripts.

We initially organized and memoed participant accounts around three related questions: how participants interpreted the assistant's state, how they engaged with its representation of them, and what their appraisals and feedback concerned. We compared accounts across participants while retaining differences in situation and opportunity to encounter cards. Contrasting cases helped refine interpretations: P07's uncertain recollection qualified accounts of acceptance; P01's timing criticism complicated positive content appraisal; P11's rule correction prompted inspection of the rendered research material. We distinguished experienced events, participant explanations, and proposed future features when constructing the findings. Retained records served as targeted checks that could narrow an interpretation, rather than substitutes for participant accounts.

The findings describe recurring concerns and differences across these accounts. We use recurrence to develop the interpretation of a phenomenon, rather than to estimate its prevalence. The analysis also preserves interviewer contributions when they materially shaped an answer, such as offering explanations for silence or attributing reflection to a card.

\subsection{Targeted Checks of Retained Records}

After excluding the researcher's development-account export, the frozen participant-export corpus contains twelve participant identifiers: the eleven interview participants with matching exports plus P10, not P12. This corpus differs in membership from the twelve-person interview sample. Its twelve exports preserve 247 logical rounds and 20 final card occurrences. These are retained-record counts, including post-deployment processing such as P11's two post-hoc rounds, rather than counts restricted to field-period actions. A logical round is a unique participant/round pair; nested attempts are internal records of that round. Card occurrences are counted from final card lists, rather than adding duplicate copies across collections. These counts orient the retained corpus and are not estimates of what participants saw.

We used existing extraction outputs and inspected relevant raw records to locate profile content, generation states, confirmation items, and feedback updates. The checks tested particular interpretations: whether an apparently silent assistant retained generation attempts, whether a criticized representation contained the relevant topic, or whether feedback had a recorded consequence. We distinguished stored outputs from reported exposure and retained references from complete historical requests. This let the records constrain causal readings without displacing participants' accounts of what mattered to them.

\begin{figure}[!tbp]
  \centering
  \includegraphics[width=\linewidth]{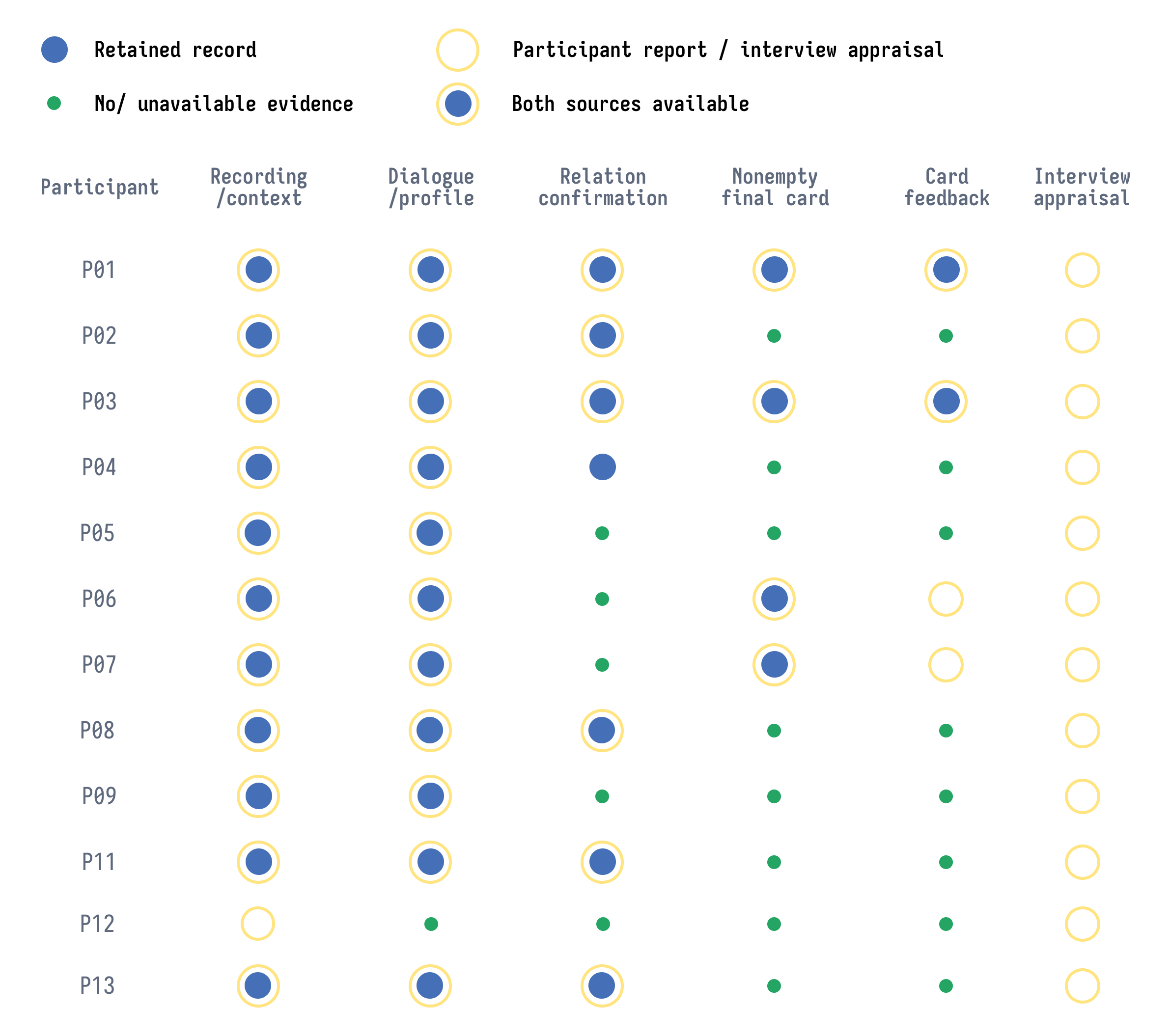}
  \caption{Evidence available across interaction objects for the twelve interview participants. Blue circles indicate retained records from participant materials, yellow outlines indicate participant report or interview appraisal, their combination indicates both sources, and green markers indicate no evidence in the corresponding source, not that an event did not occur. Rows are neither stages nor a success ranking, and retained outputs do not establish participant exposure.}
  \label{fig:evidence}
  \Description{A matrix lists P01 through P13, excluding P10, against recording and context, dialogue and profile, relation confirmation, non-empty final card, card feedback, and interview appraisal. Symbols distinguish retained records, participant accounts, both sources, and unavailable evidence. P12 has interview appraisal only.}
\end{figure}

Figure~\ref{fig:evidence} maps the sources available for the twelve interview participants across interaction objects. It distinguishes retained records from participant accounts; it does not rank participants by progress or establish exposure solely from retained output.

\begin{figure*}[!tp]
  \centering
  \includegraphics[width=\linewidth]{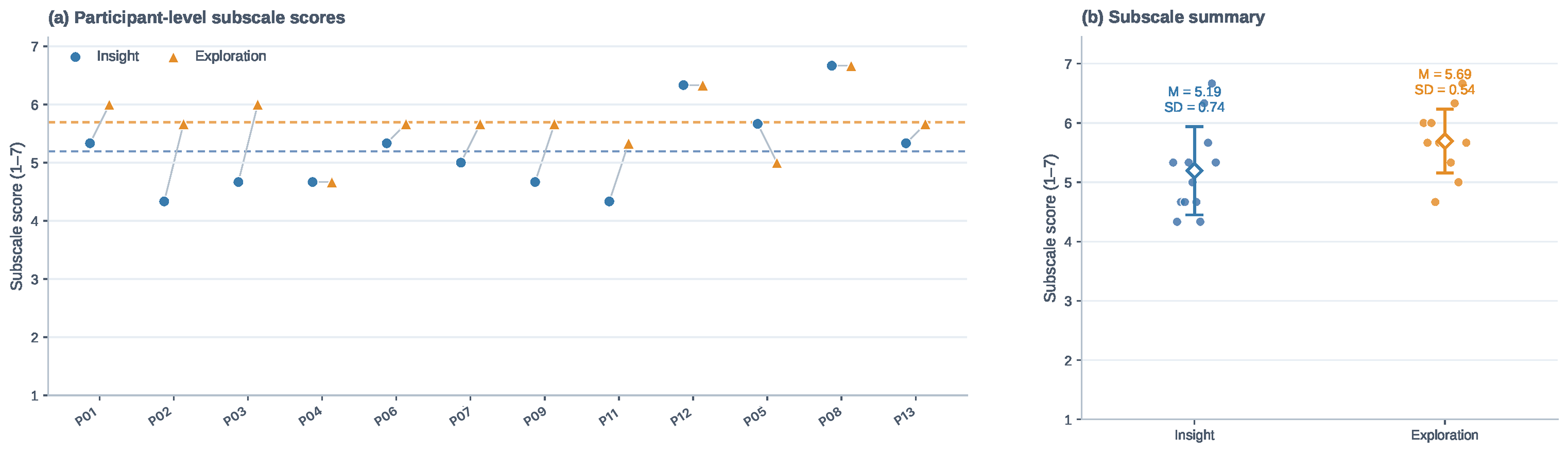}
  \caption{Participant-level scores on the Insight and Exploration subscales of the Technology-Supported Reflection Inventory (TSRI). Only these two subscales were administered, each scored as the mean of three items rated from 1 (strongly disagree) to 7 (strongly agree). Panel (a) shows the twelve participants; panel (b) shows their scores and mean \textpm{} sample SD (\textit{n}~=~12). These post-only summaries are descriptive, not evidence of change or an effect of Octopus.}
  \label{fig:tsri}
  \Description{Panel (a) plots Insight and Exploration scores for each of the twelve interview participants on a 1--7 scale. Panel (b) plots individual subscale scores with sample mean and standard deviation: Insight M=5.19, SD=0.75; Exploration M=5.69, SD=0.54. No total score or change score is shown.}
\end{figure*}

\section{Findings}

\subsection{Making Personalization Legible When Nothing Appears}
\label{sec:legibility}

P03's puzzlement began with a discrepancy between a remembered day and an empty screen. The participant considered the recording clear and substantial, yet found no card. P04 described disappointment and wanting something to appear. An absent result was therefore an encounter with the assistant, not simply the absence of one: participants had invested activity and attention, then had to decide what the emptiness meant.

For P05, even the relationship between inputs was uncertain: ``I used to think that once there was a recording, I could look at the cards,'' but ``now it seems I have to talk to this assistant first.'' The participant was working out whether the assistant's cards concerned recordings or agent dialogue. Having supplied one kind of input did not make the prerequisites or readiness of another component clear. The multiple paths described in Section~3 were an interaction problem before they became an analytic distinction.

\paragraph{Constructing an explanation from sparse signs.}

Participants then assembled explanations for missing output. P01 wondered whether the profile's focus accounted for the absence of cards. P07 reasoned that intermittent generation meant the system was probably working but did not know what to recommend. Both responses followed interviewer-offered possibilities. Neither account establishes why a particular result was absent.

The distinction mattered because each explanation suggested different work. A suspected recording problem could make another upload seem useful, whereas a profile explanation could encourage more dialogue. Interpreting silence as appropriate restraint would instead make waiting reasonable. Participants were trying to decide which response made sense from signs that did not clearly differentiate those states.

Different process states could therefore look alike when no card appeared; failure to trigger generation and an attempted generation with an empty result remain distinct.

\paragraph{Deciding what to try next.}

A post-deployment retained-record illustration from P11 shows why an endpoint label offers limited guidance. The export contains hundreds of audio-segment descriptors, while two post-hoc processing rounds targeting a selected input day record no transcript input and zero scenes, utterances, and text characters. Each round nevertheless retains three generation attempts returning empty card lists and the round-level label \mbox{\texttt{model\_decided\_silent}}. The descriptors span the export rather than just the selected day. These records establish coexisting states, not a cause of the empty output: generation had been attempted, but the label alone would not tell a participant what input was available or what to do next.

In a design discussion, P13 asked for ``something fairly static'' on an empty screen that could be scanned to understand ``what I could do next.'' The request shifted attention from producing a weaker card to providing an intelligible state and an available action. In these accounts, state ambiguity displaced diagnostic and repair work onto participants: they had to decide whether to wait, supply more material, revise a profile, seek help, or change how they requested a result. An empty screen gave them little basis for choosing among those actions.

\subsection{Negotiating How the System Represents Me}
\label{sec:negotiation}

\paragraph{Recognizing a topic, contesting its meaning.}
``It depends on the situation,'' P11 explained when discussing a profile about personal boundaries. The topic was recognizable; the difficulty was the reach of the description: ``you cannot put this whole label on me.'' A statement derived from a particular account of frustration or family responsibility was now available as a more general description of the person. P11 wanted to recover the conditions under which it applied.

P01 felt that the profile had become too focused on learning to drive: ``whatever else I talked about, it would focus more on one topic.'' The participant had moved from a broad interest in reviewing daily life toward a concrete driving concern, but still wanted other parts of life to matter. P01 also endorsed particular profile relations. The criticism was about representativeness and emphasis, rather than rejection of the entire account. The retained profile contains both driving and daily-review topics, reinforcing the distinction between having multiple entries and feeling sufficiently represented by them.

P13 contested a relation at a different level. Valuing health and wanting to gain weight were recognizable, but the proposed reason for addressing eye discomfort first did not match the participant's explanation. ``It is not because I care about my health that I want to relieve the eye pain first''; rather, that action was more feasible under the current constraints. The objection preserved the goals while revising the logic connecting them. A system could therefore be right about which concerns were present yet miss what made one actionable before another.

P11's qualification of scope, P01's emphasis concern, and P13's explanation of feasibility show why asking only whether a profile is accurate can be too coarse. A person may be negotiating the conditions under which a description holds, the balance among concerns, or a reason that should not be inferred from the goal alone.

\paragraph{Changing what the assistant will use.}
P06 encountered a profile whose priorities were prominent but difficult to act on: ``I don't know what these percentages mean, and I can't click into them.'' Visibility had supplied a number without an explanation of what it meant for future assistance or how to change it. During discussion of dialogue-based updating, the participant also objected to being unable to delete material that did not belong in the profile or was not quite accurate. Merely listing goals, P06 added, did little to help organize future plans.

These requests distinguish being able to see a representation from being able to revise it deliberately. Talking to the agent was an available route for supplying context, but participants wanted more direct handles on particular entries and their consequences. P13 wanted prompts that would help articulate what to tell the agent, including timing preferences and do-not-disturb periods. Without examples, such details could be overlooked. What the model lacked might be a concern the interface had not helped the person express.

Participants also adjusted how they described themselves in hopes of obtaining useful output. P03 reported broadening an internship-focused request toward reviewing everyday conversations after seeking researcher help. P01 moved toward a more specific driving topic. P11 tried rebuilding the profile to obtain cards and reported that the attempt failed. These contrasting strategies show people working on the system's account of them as a means of influencing its response.

Reformulation was something participants could try, but its effect was uncertain. In P03's retained history, a non-empty card list precedes the later full profile rebuild around daily review; that rebuild therefore cannot explain the first retained card.

P02 wanted to start a new profile while retaining older ones to revisit ``a year or two later.'' P01 envisaged how completing the driving test would make a later conversation concern different things. These are requests about the life of a representation: when it should change, when an earlier goal should cease guiding assistance, and how a past account can remain available without defining the present.

P07's hesitation about \emph{Get to Know Me Again} illustrates the stakes of that distinction. The participant had continued chatting rather than use the control: ``I was afraid that after clicking it, the earlier records would be gone.'' The interviewer described restarting the profile, while the field documentation specifies retention of recordings and earlier versions. Preserving backend history did not make continuity legible to the participant. A reset control brought together concerns about a fresh start, loss, and what the system would remember.

\paragraph{Keeping a say in the interpretation.}
Even the wording presented for appraisal could need correction. P11 asked to remove ``do not'' from two rules: ``remove that `do not' and it should be right.'' The supplied preparation template had added a negation to an already-negative preference, turning dislike of roundabout communication into ``Do not dislike indirect, roundabout communication.'' This transformation is consistent with the request, although the exact session file is not independently linked. It is a boundary case about the displayed sentence, rather than evidence of a stored causal-edge error. Correcting its presentation should not automatically revise the underlying preference.

P11 proposed making personal mini-cards alongside the assistant's cards: ``my own thoughts,'' so the two could be compared. The request went beyond editing an AI description to preserving a parallel account. The participant wanted a place from which to interpret the same experience, rather than having every contribution disappear into a revised model statement.

This desire coexisted with openness to an unfamiliar perspective. P08 described receiving an answer they had not anticipated and then thinking along the assistant's line of thought. P13, discussing possible risks, worried about the other side of that experience: AI might ``define which moments are meaningful'' and guide reflection along its own logic. This was a concern about a possible influence, not a report of demonstrated dependency or harm. Together, these accounts place authorship alongside accuracy and control. An interpretation can be useful because it is new, while still needing room to be disputed, compared, or set aside.

\subsection{A Click Does Not Tell Us What Was Valued}
\label{sec:attribution}

P02 initially gave a positive answer to a question about cards. Then the participant clarified: ``I thought that was a card.'' The item was a profile relation awaiting confirmation, and P02 reported no final-card experience. The answer was meaningful, but its meaning depended on identifying the object. Treating it as evidence of card quality would relocate the appraisal to something the participant had not experienced.

P02's clarification locates the appraisal. A further question is what the assistant makes of the response. After interpreting a person into a representation, it may interpret that person's feedback as evidence for changing the representation. The action need not specify the change the person had in mind.

\paragraph{An ambiguous action could still change the model.}
P03 described accepting a card because ``the task I gave it was completed quite well.'' P06 generally accepted cards partly because ``getting a card generated is very difficult,'' alongside positive comments about their summaries. P07 was less certain about the action itself: ``I forget whether I clicked accept; anyway, I didn't click reject.'' Task satisfaction, appreciation of a scarce result, and uncertain recollection cannot be treated as one evaluative signal.

In one retained case, an action had a concrete consequence despite this ambiguity. P01's export records an acceptance event with an applied change to the driving goal's priority, from 0.5 to 0.525, across profile versions 29 and 30. The feedback dimension is recorded as \texttt{unspecified}. The record establishes a priority update, but leaves open what the participant was endorsing. P06's explanation cannot be assigned to P01's action, and a stored update does not show that later assistance improved. The action changed the model without specifying what the participant meant by accepting. Section~\ref{sec:negotiation} concerned the assistant's interpretation of the person; here, its interpretation of the response also remained open to question.

\paragraph{Good content could arrive at the wrong time.}
P01 reported ``no errors in the content'' of driving-related cards, yet found them ``too late.'' The participant's favorable appraisal remained conditional: ``if it had been at the time, it would have been quite helpful.'' Content and timing therefore called for different responses. Generating more of the same content would not necessarily address the concern.

P06 criticized transcription while valuing the persona's important points and the cards' organization of time and tasks. The cards helped bring together what happened in different periods and the state of several tasks. Yet the same participant criticized a profile page that merely listed goals without helping plan the next steps. A single positive or negative system rating would blur criticism of input quality, recognition of a representation, and appreciation of organization.

Both P01 and P06 have retained profiles, generation records, and cards. Those artifacts support the coexistence of upstream criticism and downstream positive appraisal; the criticized transcript segments are not linked to the appraised outputs. These are stage-specific judgments, rather than evidence that an upstream error was repaired along the way.

\paragraph{Value appeared around more than cards.}
P03 valued cards that organized internship discussions and informal conversations, helping revisit the day. P01 described another route to recollection: looking through recordings and transcripts while checking the system. ``You discover that many things happened that day, and the memories come back.'' A rare gathering with friends gave that record commemorative value. The immediate task was checking the system, yet reviewing the material also made a day available to remember.

P11 located brief self-examination in onboarding dialogue about taking family members on a trip. The conversation prompted consideration of what the participant had contributed to the family and achieved personally. The account was explicitly brief: ``I thought about myself briefly then, but soon my attention returned to going to Beijing.'' The value here belonged to an exchange around describing oneself, even without a final card.

Reviewing material and describing oneself were meaningful parts of using Octopus, even without a final recommendation. Unequal card exposure and prompted questions about reflection preclude ranking those occasions. They do, however, explain why evaluating only the final card would miss part of the experience.

The exit questionnaire provides a descriptive complement to these accounts (Figure~\ref{fig:tsri}), showing participant-level Insight and Exploration scores. Because it was administered only at exit, we do not treat these scores as evidence of change or effectiveness.

\section{Discussion}

\subsection{Make Personalization States Legible}

Participants' explanations for empty screens connect to established accounts of reasoning about invisible algorithms. In Eslami et al.'s study, users sometimes attributed absent Facebook posts to friends or relationships rather than filtering \cite{Eslami2015Invisible}. Rader and Gray likewise document diverse beliefs about feed curation and their possible consequences for how people act \cite{RaderGray2015Beliefs}. Octopus's empty result invited explanations about several parts of personalization: usable context, profile readiness, and whether processing had occurred. The question was often where the process had reached, before it could be why a recommendation had been selected. Explainable-AI design research also identifies why and why-not questions as user explanation needs \cite{Liao2020QuestioningAI}; it provides background for these needs rather than evidence about Octopus's empty results.

That distinction points to \emph{actionable state legibility}. A participant may need to know whether relevant context is available, whether processing is ongoing, whether a prerequisite remains unmet, or whether generation has been attempted. A system should distinguish appropriate restraint from unavailable input only to the extent its evidence permits; P11's post-hoc stored reason label was insufficient for that distinction. When uncertainty remains, the interface should communicate it rather than present a model-intention story as a diagnosis.

More visibility is not automatically better personalization. Rader et al. found explanations more useful for awareness and judgments of control than for assessing output correctness or sensibility \cite{Rader2018Explanations}. In algorithmic peer assessment, Kizilcec found that additional information did not improve trust monotonically \cite{Kizilcec2016Transparency}. These results caution against both exposing all internal detail and treating an understandable explanation as validation of the underlying representation.

P13's request for a small, persistent indication of what to do next gives this design goal a concrete form. Such an indication could clarify whether to wait, add context, select a date, or take no further action. It should reduce unnecessary uploads and repeated self-description rather than turn the user into a backend diagnostician. Records linking a visible state to an operation can support that interface; the intended benefit is a better basis for action, not a guarantee that the assistant understands the person correctly.

\subsection{Make Model-Derived Representations Negotiable}
\label{sec:discussion-negotiation}

Participants often agreed with a qualification. A participant might recognize a goal but dispute its motive, recognize a topic but contest its scope, or accept a present description while wanting it to expire. Treating those responses as binary corrections would erase information that matters to subsequent assistance. Negotiability calls for preserving the distinction the person is trying to make.

Appraisal of inferred personalization also extends beyond accuracy in other settings. Dolin et al. found that perceptions of online targeting inferences depended on how an inference was made, its accuracy and sensitivity, and who might learn it \cite{Dolin2018Inferences}. This provides background for multidimensional appraisal; the specific negotiation requests here come from the Octopus accounts.

Scrutable user models already support inspection and control, including natural-language models that people can adjust \cite{KayKummerfeld2012Scrutable,Balog2019Scrutable}. Explanation-based correction connects explanations with corrective input \cite{kulesza2015correction}. The Octopus accounts concern the units of change when the model describes a person. In addition to editing a value, a person may need to specify a situation, revise a reason, question a priority, set a time boundary, or retain a former description as history. Correcting a prediction and negotiating an account of a person overlap, but need not involve the same units of change.

Concrete controls could let a participant say ``this applies at work,'' ``the goal is right, but that is not my reason,'' or ``keep this in my history, but stop using it for current suggestions.'' Such requests should be linked to the statement or relation concerned and should receive a visible account of what changed. P06's percentages show why inspectability without interpretable consequences can be frustrating; P07's reset concern shows why retained history without an understandable history interface can feel precarious. These are candidate directions for design, rather than mechanisms evaluated in this deployment.

Negotiation also involves authority over interpretation. P11's personal mini-cards would preserve a participant's account alongside the assistant's. P08's openness to a new perspective and P13's concern about who selects meaningful moments suggest that useful interpretation need not end in agreement. The aim can be productive comparison, with ways to contest or decline a framing. Participant endorsement supplies evidence of perceived coverage and personal relevance; it is one source of evidence, not a sufficient criterion for semantic validity.

\subsection{Make Feedback Attributable}

The revision controls discussed in Section~\ref{sec:discussion-negotiation} also need to address how the assistant interpreted a response. P01's accept event had a concrete priority consequence, while its evaluative dimension remained unspecified. Users need a way to inspect and contest this interpretation of their feedback as well as the original representation. Object, version, evaluative dimension, requested change, and resulting update help make that exchange identifiable.

This does not require making every interaction into a questionnaire. A lightweight first step could distinguish a concern about content, timing, personal relevance, representation, or the interface, with an optional explanation and an explicit way to express uncertainty. A correction to a displayed sentence should remain distinguishable from rejection of the underlying goal. A request to stop a card should remain distinguishable from a request to remove a value from the profile. Kuo et al. separate interaction behavior from subjective perceptions \cite{kuo2026proactive}, while recommender research distinguishes experienced quality from behavior and documents variability in feedback signals \cite{Knijnenburg2012UX,Jawaheer2014Feedback}. The Octopus update case makes the consequence of interpreting that signal visible.

When feedback changes the representation, the user should be able to see what the system learned from it. The one retained P01 priority-update case demonstrates why this matters even for an ordinary acceptance action. Interactive-machine-learning research describes incremental updates from user input and the need for inspectable effects and richer controls to steer the learner \cite{Amershi2014Power}. Preserving the link from feedback to an applied update would let a user contest the interpretation of their response, as well as the original recommendation. More precise records can establish that an update occurred. They cannot fully determine why the person clicked or what change was intended. An explanation from the participant can clarify the exchange, but need not reveal one fixed meaning: a response may express several concerns, or be reconsidered later.

The same principle applies to research. Asking where value occurred and showing the relevant artifact can be more informative than treating all responses as evaluations of the final card. Participant feedback itself still needs clarification: P02's account shows that asking the user is the beginning of attribution, not an automatic resolution of it. A process-oriented evaluation can accommodate value in dialogue, review, and recommendations without turning uneven exposure into a comparison of their effectiveness.

\subsection{Everyday Context Is Curated}

\paragraph{What never enters the record.}
Personal tracking is embedded in everyday and social practice \cite{Rooksby2014Lived}. P03 paused recording for confidential workplace discussions. P06 described little general concern about privacy but still selectively omitted work meetings. These are situated boundaries, not contradictory attitudes. A willingness to use a listening assistant did not grant it access to every conversation or to the concerns of everyone present. Selection also protected other people's information and kept some parts of work outside the system's view. Smart-speaker research likewise identifies privacy concerns among primary, secondary, and incidental users, placing people other than the operator within the scope of listening-system design \cite{Lau2018Alexa}.

Some parts of life never make sound. In discussing course-related pressures, P12 clarified that the concern had largely been something thought internally. The exchange followed an interviewer question about whether the topic appeared in recordings; it concerns the limits of expressed context. Silent reading, private deliberation, or a goal never mentioned aloud can matter without becoming available to ambient listening. This limit is consistent with lifelogging critiques of total capture as an account of meaningful lived experience \cite{SellenWhittaker2010BeyondCapture}. A sound environment is not a complete person.

\paragraph{How recording changes what enters.}
Capability expectations shaped the available material as well. P05 anticipated difficulty with dialect-heavy family conversations. P13 described deliberately using Mandarin to restate material and reduce the effect of dialect on recognition. Here, participants were not only selecting what to record; they were adapting expression to what they believed the system could understand. Luger and Sellen describe users simplifying phrasing and changing enunciation or accent in response to perceived conversational-agent capabilities \cite{LugerSellen2016BadPA}. Noisy or overlapping conversation further complicated what seemed usable. These adaptations echo personal-informatics accounts of tool choices, changing collection practices, and workarounds for missing context \cite{Epstein2015LivedModel,Choe2014QuantifiedSelf}. Here they concerned speech made available to a listening assistant.

Study demands provided another influence. P01 described leaving recording on partly to meet the duration requirement and avoid forgetting to restart. A six-hour target can make recording a task with its own strategies, while reviewing material to check the system can incidentally prompt recollection. These experiences belong to the deployment, but the context they produce should not be mistaken for an untouched sample of everyday life.

The resulting record was partly co-produced by participants, capture technology, social constraints, and the study protocol. Calling selection merely bias would overlook agency, privacy management, and adaptation. A negotiable assistant should make room for people to explain what is absent without requiring them to surrender that boundary. For example, a participant might indicate that a domain matters but should not be recorded, or that a profile lacks a concern they prefer to describe directly.

P03's request for cross-day linkage adds a temporal dimension. The participant wanted a topic mentioned on the first, fifth, and tenth days to be connected and developed, rather than only summarized day by day. This is a participant-grounded design aspiration, not evidence that such a feature worked. It leaves a longer-term design question: how should a participant decide which selectively available moments continue to shape the assistant's account of them? The present deployment identifies the request, rather than resolving that question.

\section{Limitations}

\paragraph{Study mediation and unequal interaction opportunities.}
Participants encountered different amounts of card output, usable context, researcher support, and opportunity to interact. This heterogeneity informed the range of experiences analyzed, but provides no controlled comparison of stages, reflection mechanisms, or recommendation effectiveness. Interviews also included operational explanations and appraisal of prepared representations. We retained interviewer contributions where they affected interpretation; the exact file displayed in every session remains unlinked, particularly limiting the rendering inference in P11's case. The recording target further changed how participants collected material.

\paragraph{Selection and study-shaped behavior.}
The analytic sample overrepresents people able and willing to sustain the recording requirement and study protocol; those unable to do so may have encountered different or more severe barriers. Study requirements and compensation, including its dependence on non-empty card output, may have encouraged sustained recording and pursuit of cards. Observed behavior was therefore partly study-shaped, bounding its ecological interpretation.

\paragraph{Retained records and experienced state.}
The exports support selected states and updates, rather than a complete experienced causal chain. Historical runtime requests and client-exposure evidence are incomplete, limiting explanations of output differences and their consequences. Interpretation also depends on translated interview excerpts selected through researcher-led analysis. Large-language-model comparison coding and record retrieval may have influenced which passages came to the researcher's attention; checking each passage against its source constrained this influence.

\paragraph{Short duration and no long-term follow-up.}
Twelve days is short relative to the ambitions of longitudinal personalization. The exit interviews provide near-term accounts, not follow-up over subsequent months. They cannot establish whether negotiated representations remain useful, users' interpretations stabilize, feedback meanings drift, or burden and value accumulate. Requests for history and temporal controls identify needs to investigate over longer periods; their usefulness over those periods remains untested.

\section{Conclusion}

An absent expected result could leave one participant wondering about the recording, another about the profile, and another about the assistant's judgment. Those explanations mattered because participants then had to choose what to do. When a representation became visible, the questions grew more personal: a topic could be recognizable while its scope, reason, or continued relevance remained contested. Responding introduced another interpretive step, as a click could change a priority without specifying what the person meant to endorse.

Longitudinal personalization thus became an interaction object in its own right. A central concern was the evolving account of the person and how it would be used. Interfaces need to leave room to qualify that account, retain a different interpretation, and question what the assistant learned from a response. The context behind it remains partial, shaped by what people choose, can, and are willing to make available.

\section*{Use of Generative AI}
Large language models were used for comparison coding of interviews and retrieval from deployment records (Section~\ref{sec:qualitative-analysis}), and to assist with translating and polishing author-written drafts. The authors reviewed all content and are responsible for it.


\begin{thebibliography}{99}

\bibitem{Amershi2014Power}
Saleema Amershi, Maya Cakmak, W. Bradley Knox, and Todd Kulesza.
\newblock 2014. Power to the People: The Role of Humans in Interactive Machine Learning.
\newblock \emph{AI Magazine} 35, 4 (2014), 105--120.
\newblock \url{https://doi.org/10.1609/aimag.v35i4.2513}.

\bibitem{amershi2019guidelines}
Saleema Amershi, Dan Weld, Mihaela Vorvoreanu, Adam Fourney, Besmira Nushi, Penny Collisson, Jina Suh, Shamsi Iqbal, Paul N. Bennett, Kori Inkpen, Jaime Teevan, Ruth Kikin-Gil, and Eric Horvitz.
\newblock 2019. Guidelines for Human-AI Interaction.
\newblock In \emph{Proceedings of the 2019 CHI Conference on Human Factors in Computing Systems}, 1--13.
\newblock \url{https://doi.org/10.1145/3290605.3300233}.

\bibitem{Balog2019Scrutable}
Krisztian Balog, Filip Radlinski, and Shushan Arakelyan.
\newblock 2019. Transparent, Scrutable and Explainable User Models for Personalized Recommendation.
\newblock In \emph{Proceedings of the 42nd International ACM SIGIR Conference on Research and Development in Information Retrieval}, 265--274.
\newblock \url{https://doi.org/10.1145/3331184.3331211}.

\bibitem{Bentvelzen2021TSRI}
Marit Bentvelzen, Jasmin Niess, Mikołaj P. Woźniak, and Paweł W. Woźniak.
\newblock 2021. The Development and Validation of the Technology-Supported Reflection Inventory.
\newblock In \emph{Proceedings of the 2021 CHI Conference on Human Factors in Computing Systems}, 1--8.
\newblock \url{https://doi.org/10.1145/3411764.3445673}.

\bibitem{Bentvelzen2022ReflectionResources}
Marit Bentvelzen, Paweł W. Woźniak, Pia S. F. Herbes, Evropi Stefanidi, and Jasmin Niess.
\newblock 2022. Revisiting Reflection in HCI: Four Design Resources for Technologies that Support Reflection.
\newblock \emph{Proceedings of the ACM on Interactive, Mobile, Wearable and Ubiquitous Technologies} 6, 1 (2022), 1--27.
\newblock \url{https://doi.org/10.1145/3517233}.

\bibitem{braun2006using}
Virginia Braun and Victoria Clarke.
\newblock 2006. Using Thematic Analysis in Psychology.
\newblock \emph{Qualitative Research in Psychology} 3, 2 (2006), 77--101.
\newblock \url{https://doi.org/10.1191/1478088706qp063oa}.

\bibitem{braun2019reflecting}
Virginia Braun and Victoria Clarke.
\newblock 2019. Reflecting on Reflexive Thematic Analysis.
\newblock \emph{Qualitative Research in Sport, Exercise and Health} 11, 4 (2019), 589--597.
\newblock \url{https://doi.org/10.1080/2159676X.2019.1628806}.

\bibitem{Choe2014QuantifiedSelf}
Eun Kyoung Choe, Nicole B. Lee, Bongshin Lee, Wanda Pratt, and Julie A. Kientz.
\newblock 2014. Understanding Quantified-Selfers' Practices in Collecting and Exploring Personal Data.
\newblock In \emph{Proceedings of the SIGCHI Conference on Human Factors in Computing Systems}, 1143--1152.
\newblock \url{https://doi.org/10.1145/2556288.2557372}.

\bibitem{choi2026ina}
Juheon Choi, Juyong Lee, Jian Kim, ChanYoung Kim, Taywon Min, W. Bradley Knox, Min Kyung Lee, and Kimin Lee.
\newblock 2026. State Your Intention to Steer Your Attention: An AI Assistant for Intentional Digital Living.
\newblock In \emph{Proceedings of the 2026 CHI Conference on Human Factors in Computing Systems}, 1--29.
\newblock \url{https://doi.org/10.1145/3772318.3791404}.

\bibitem{Dolin2018Inferences}
Claire Dolin, Ben Weinshel, Shawn Shan, Chang Min Hahn, Euirim Choi, Michelle L. Mazurek, and Blase Ur.
\newblock 2018. Unpacking Perceptions of Data-Driven Inferences Underlying Online Targeting and Personalization.
\newblock In \emph{Proceedings of the 2018 CHI Conference on Human Factors in Computing Systems}, 1--12.
\newblock \url{https://doi.org/10.1145/3173574.3174067}.

\bibitem{Epstein2015LivedModel}
Daniel A. Epstein, An Ping, James Fogarty, and Sean A. Munson.
\newblock 2015. A Lived Informatics Model of Personal Informatics.
\newblock In \emph{Proceedings of the 2015 ACM International Joint Conference on Pervasive and Ubiquitous Computing}, 731--742.
\newblock \url{https://doi.org/10.1145/2750858.2804250}.

\bibitem{Eslami2015Invisible}
Motahhare Eslami, Aimee Rickman, Kristen Vaccaro, Amirhossein Aleyasen, Andy Vuong, Karrie Karahalios, Kevin Hamilton, and Christian Sandvig.
\newblock 2015. "I always assumed that I wasn't really that close to [her]": Reasoning about Invisible Algorithms in News Feeds.
\newblock In \emph{Proceedings of the 33rd Annual ACM Conference on Human Factors in Computing Systems}, 153--162.
\newblock \url{https://doi.org/10.1145/2702123.2702556}.

\bibitem{FleckFitzpatrick2010Reflection}
Rowanne Fleck and Geraldine Fitzpatrick.
\newblock 2010. Reflecting on Reflection: Framing a Design Landscape.
\newblock In \emph{Proceedings of the 22nd Conference of the Computer-Human Interaction Special Interest Group of Australia on Computer-Human Interaction}, 216--223.
\newblock \url{https://doi.org/10.1145/1952222.1952269}.

\bibitem{gao2024collabcoder}
Jie Gao, Yuchen Guo, Gionnieve Lim, Tianqin Zhang, Zheng Zhang, Toby Jia-Jun Li, and Simon Tangi Perrault.
\newblock 2024. CollabCoder: A Lower-barrier, Rigorous Workflow for Inductive Collaborative Qualitative Analysis with Large Language Models.
\newblock In \emph{Proceedings of the 2024 CHI Conference on Human Factors in Computing Systems}, Article 11, 1--29.
\newblock \url{https://doi.org/10.1145/3613904.3642002}.

\bibitem{Jawaheer2014Feedback}
Gawesh Jawaheer, Peter Weller, and Patty Kostkova.
\newblock 2014. Modeling User Preferences in Recommender Systems: A Classification Framework for Explicit and Implicit User Feedback.
\newblock \emph{ACM Transactions on Interactive Intelligent Systems} 4, 2 (2014), 1--26.
\newblock \url{https://doi.org/10.1145/2512208}.

\bibitem{bloom2026}
Matthew Jörke, Defne Genç, Valentin Teutschbein, Shardul Sapkota, Sarah Chung, Paul Schmiedmayer, Maria Ines Campero, Abby C. King, Emma Brunskill, and James A. Landay.
\newblock 2026. Bloom: Designing for LLM-Augmented Behavior Change Interactions.
\newblock In \emph{Proceedings of the 2026 CHI Conference on Human Factors in Computing Systems}, 1--27.
\newblock \url{https://doi.org/10.1145/3772318.3790506}.

\bibitem{KayKummerfeld2012Scrutable}
Judy Kay and Bob Kummerfeld.
\newblock 2012. Creating personalized systems that people can scrutinize and control: Drivers, principles and experience.
\newblock \emph{ACM Transactions on Interactive Intelligent Systems} 2, 4 (2012), 1--42.
\newblock \url{https://doi.org/10.1145/2395123.2395129}.

\bibitem{Kizilcec2016Transparency}
René F. Kizilcec.
\newblock 2016. How Much Information?: Effects of Transparency on Trust in an Algorithmic Interface.
\newblock In \emph{Proceedings of the 2016 CHI Conference on Human Factors in Computing Systems}, 2390--2395.
\newblock \url{https://doi.org/10.1145/2858036.2858402}.

\bibitem{Knijnenburg2012UX}
Bart P. Knijnenburg, Martijn C. Willemsen, Zeno Gantner, Hakan Soncu, and Chris Newell.
\newblock 2012. Explaining the User Experience of Recommender Systems.
\newblock \emph{User Modeling and User-Adapted Interaction} 22, 4--5 (2012), 441--504.
\newblock \url{https://doi.org/10.1007/s11257-011-9118-4}.

\bibitem{kulesza2015correction}
Todd Kulesza, Margaret Burnett, Weng-Keen Wong, and Simone Stumpf.
\newblock 2015. Principles of Explanatory De\mbox{b}ugging to Personalize Interactive Machine Learning.
\newblock In \emph{Proceedings of the 20th International Conference on Intelligent User Interfaces}, 126--137.
\newblock \url{https://doi.org/10.1145/2678025.2701399}.

\bibitem{kuo2026proactive}
Nadine Kuo, Agnia Sergeyuk, Valerie Chen, and Maliheh Izadi.
\newblock 2026. Developer Interaction Patterns with Proactive AI: A Five-Day Field Study.
\newblock In \emph{Proceedings of the 31st International Conference on Intelligent User Interfaces}, 349--362.
\newblock \url{https://doi.org/10.1145/3742413.3789148}.

\bibitem{Lau2018Alexa}
Josephine Lau, Benjamin Zimmerman, and Florian Schaub.
\newblock 2018. Alexa, Are You Listening?: Privacy Perceptions, Concerns and Privacy-seeking Behaviors with Smart Speakers.
\newblock \emph{Proceedings of the ACM on Human-Computer Interaction} 2, CSCW (2018), 1--31.
\newblock \url{https://doi.org/10.1145/3274371}.

\bibitem{Li2010PersonalInformatics}
Ian Li, Anind Dey, and Jodi Forlizzi.
\newblock 2010. A Stage-Based Model of Personal Informatics Systems.
\newblock In \emph{Proceedings of the SIGCHI Conference on Human Factors in Computing Systems}, 557--566.
\newblock \url{https://doi.org/10.1145/1753326.1753409}.

\bibitem{Liao2020QuestioningAI}
Q. Vera Liao, Daniel Gruen, and Sarah Miller.
\newblock 2020. Questioning the AI: Informing Design Practices for Explainable AI User Experiences.
\newblock In \emph{Proceedings of the 2020 CHI Conference on Human Factors in Computing Systems}, 1--15.
\newblock \url{https://doi.org/10.1145/3313831.3376590}.

\bibitem{LugerSellen2016BadPA}
Ewa Luger and Abigail Sellen.
\newblock 2016. ``Like Having a Really Bad PA'': The Gulf between User Expectation and Experience of Conversational Agents.
\newblock In \emph{Proceedings of the 2016 CHI Conference on Human Factors in Computing Systems}, 5286--5297.
\newblock \url{https://doi.org/10.1145/2858036.2858288}.

\bibitem{RaderGray2015Beliefs}
Emilee Rader and Rebecca Gray.
\newblock 2015. Understanding User Beliefs About Algorithmic Curation in the Facebook News Feed.
\newblock In \emph{Proceedings of the 33rd Annual ACM Conference on Human Factors in Computing Systems}, 173--182.
\newblock \url{https://doi.org/10.1145/2702123.2702174}.

\bibitem{Rader2018Explanations}
Emilee Rader, Kelley Cotter, and Janghee Cho.
\newblock 2018. Explanations as Mechanisms for Supporting Algorithmic Transparency.
\newblock In \emph{Proceedings of the 2018 CHI Conference on Human Factors in Computing Systems}, 1--13.
\newblock \url{https://doi.org/10.1145/3173574.3173677}.

\bibitem{Rooksby2014Lived}
John Rooksby, Mattias Rost, Alistair Morrison, and Matthew Chalmers.
\newblock 2014. Personal Tracking as Lived Informatics.
\newblock In \emph{Proceedings of the SIGCHI Conference on Human Factors in Computing Systems}, 1163--1172.
\newblock \url{https://doi.org/10.1145/2556288.2557039}.

\bibitem{Samaradivakara2026Before}
Yasith Samaradivakara, Valdemar Danry, Paul Liang, and Pattie Maes.
\newblock 2026. Before You Say It: Anticipating Verbal Behavior from Longitudinal Everyday Conversations with LLMs.
\newblock In \emph{Proceedings of the 39th Annual ACM Symposium on User Interface Software and Technology}.
\newblock \url{https://doi.org/10.1145/3830398.3830532}.
\newblock Author version: \url{https://arxiv.org/abs/2608.13454}.

\bibitem{schroeder2025llmqual}
Hope Schroeder, Marianne Aubin Le Qu\'{e}r\'{e}, Casey Randazzo, David Mimno, and Sarita Schoenebeck.
\newblock 2025. Large Language Models in Qualitative Research: Uses, Tensions, and Intentions.
\newblock In \emph{Proceedings of the 2025 CHI Conference on Human Factors in Computing Systems}, Article 481, 1--17.
\newblock \url{https://doi.org/10.1145/3706598.3713120}.

\bibitem{SellenWhittaker2010BeyondCapture}
Abigail J. Sellen and Steve Whittaker.
\newblock 2010. Beyond Total Capture: A Constructive Critique of Lifelogging.
\newblock \emph{Communications of the ACM} 53, 5 (2010), 70--77.
\newblock \url{https://doi.org/10.1145/1735223.1735243}.

\bibitem{Shaikh2025GUM}
Omar Shaikh, Shardul Sapkota, Shan Rizvi, Eric Horvitz, Joon Sung Park, Diyi Yang, and Michael S. Bernstein.
\newblock 2025. Creating General User Models from Computer Use.
\newblock In \emph{Proceedings of the 38th Annual ACM Symposium on User Interface Software and Technology}, 1--23.
\newblock \url{https://doi.org/10.1145/3746059.3747722}.

\bibitem{Zulfikar2024Memoro}
Wazeer Deen Zulfikar, Samantha Chan, and Pattie Maes.
\newblock 2024. Memoro: Using Large Language Models to Realize a Concise Interface for Real-Time Memory Augmentation.
\newblock In \emph{Proceedings of the CHI Conference on Human Factors in Computing Systems}, 1--18.
\newblock \url{https://doi.org/10.1145/3613904.3642450}.

\bibitem{xiao2023supporting}
Ziang Xiao, Xingdi Yuan, Q. Vera Liao, Rania Abdelghani, and Pierre-Yves Oudeyer.
\newblock 2023. Supporting Qualitative Analysis with Large Language Models: Combining Codebook with GPT-3 for Deductive Coding.
\newblock In \emph{Companion Proceedings of the 28th International Conference on Intelligent User Interfaces}, 75--78.
\newblock \url{https://doi.org/10.1145/3581754.3584136}.

\end{thebibliography}
\end{document}